\documentclass[pdflatex,sn-mathphys-ay]{sn-jnl}

\usepackage{graphicx}
\usepackage{tikz}
\usetikzlibrary{arrows.meta,positioning}
\usepackage{multirow}
\usepackage{amsmath,amssymb,amsfonts}
\usepackage{amsthm}
\usepackage{mathrsfs}
\usepackage[title]{appendix}
\usepackage{xcolor}
\usepackage{textcomp}
\usepackage{manyfoot}
\usepackage{booktabs}
\usepackage{listings}
\usepackage{url}
\usepackage[utf8]{inputenc}
\lstdefinestyle{Rcode}{language=R,basicstyle=\ttfamily\small,breaklines=true,
  frame=single,columns=fullflexible,showstringspaces=false}
\providecommand{\pkg}[1]{\texttt{#1}}
\providecommand{\proglang}[1]{\textsf{#1}}
\providecommand{\code}[1]{\texttt{#1}}
\lstnewenvironment{Code}{\lstset{style=Rcode}}{}

\begin{document}

\title{SSPICE: A Systematic Skip-Pattern Integrity and Consistency Engine for Data Editing in R}

\author*[1]{\fnm{Pierpaolo} \sur{Massoli}}

\email{pimassol@istat.it}
\affil[1]{\orgdiv{Directorate for Methodology and Statistical Process Design (DCME)},
\orgname{Italian National Institute of Statistics (ISTAT)},
\orgaddress{\street{Via Cesare Balbo 16},\city{Rome},\postcode{00184},\country{Italy}}}


\abstract{
Statistical data editing requires checking recorded values together with the
structural dependencies and conditions that determine which fields apply.
These requirements arise in statistical and administrative registers as well
as questionnaire data. The \proglang{R} package \pkg{SSPICE} integrates
structural metadata, consistency checks,
record-level diagnostics, and stochastic correction in a unified workflow.
Structural dependencies are represented by a directed acyclic graph, with
questionnaire routing as one application, while auxiliary variables and
logical edits encode additional consistency requirements. Candidate
corrections are generated through a local stochastic search with
simulated-annealing acceptance, using replacement distributions estimated
from a fixed pool of valid donor records. This article describes the package
interfaces and implementation, together with procedures for exporting results
and independently verifying corrected records. A synthetic questionnaire
application illustrates the workflow and compares it with an
optimization-based editing procedure implemented using another
\proglang{R} package within the Fellegi--Holt minimum-change framework.
The comparison considers the ability to restore consistency, computational
time, and the number of modified values. Particular attention is given to
distinguishing admissibility of corrected records from minimum-cost
correction and to documenting unresolved cases. The resulting workflow
supports reproducible evaluation of structured statistical data editing, from
metadata specification to verification of the final output.
}

\maketitle


\section{Introduction}\label{sec:intro}

The purpose of statistical editing is to assess whether observations
gathered into an input dataset meet the requirements established by
subject-matter experts and to detect inconsistencies requiring correction.
The classical formulation of \citet{FellegiHolt1976} seeks changes that
restore consistency while minimizing modification cost.
This is a non-trivial task in real-world applications, where large
datasets can make correction computationally demanding, and preserving
statistical information may require changing a different set of
values from that selected by a minimum-change criterion.
In official statistical production, editing also involves
managing metadata, distinguishing structural missingness
from missing responses, retaining record identifiers, and
documenting unresolved cases \citep{deWaal2011}.
Structural interdependence characterizes many complex
datasets, including statistical and administrative registers
governed by cross-variable dependency rules. An entity classification,
legal status, or recorded activity may determine which attributes are
applicable and which must remain absent. For example, an employment
condition can determine whether employee-related fields are required in a
business register.
The meaning of a blank therefore depends on the state of other variables.
Questionnaire routing is a familiar instance of the same principle: an
answer may activate or skip subsequent questions. Changing an upstream
value can repair one inconsistency while introducing another. A correction
procedure must account for these dependencies as well as the domains of
the individual fields.
This paper presents \pkg{SSPICE}, the Systematic Skip-Pattern Integrity and
Consistency Engine \citep{SSPICE}, an \proglang{R} package available on CRAN
and GitHub. It implements a metadata-driven workflow connecting structural
and logical specifications to data preparation, consistency checks,
record-level diagnostics, and stochastic correction. The package addresses
structured statistical data with explicit dependencies among fields,
including statistical registers, administrative registers, and
questionnaires. Its structural representation uses categorical states
and conditions of presence or absence. Quantitative fields can be
represented structurally by presence or absence, while their observed
values can enter auxiliary definitions and arithmetic edits. Discrete
numerical domains can also be represented by explicit categories. These
representations distinguish the applicability and structural state of a
field from the numerical conditions imposed on its value.
Using user-defined structural metadata, supplied through its routing
interface, \pkg{SSPICE} builds a directed acyclic graph (DAG) whose nodes
represent variables or contracted logical groups and whose edges represent
state-dependent transitions. For questionnaire data, these transitions
express response paths; for register data, they can express dependencies
governing the applicability and required presence of attributes. This
structure supports graph analysis and a numerical representation of
records for detecting violations of the encoded dependencies. Auxiliary
variables encode derived information, while logical-edit variables
introduce additional consistency requirements. Earlier work explored
graph-based questionnaire modelling and the automatic generation of edit
rules from questionnaire metadata \citep{Massoli2008,LoCastroMassoli2021}.
The present article concentrates on the software interfaces,
implementation, and practical use of \pkg{SSPICE}. A formal theoretical
treatment of the underlying framework is beyond its scope.
Validation determines whether a record meets the specification, diagnosis
identifies violated requirements and relevant fields, and correction
generates replacement values. Certifying minimum modification cost is a
separate task: it requires establishing that no admissible correction has a
lower cost. A procedure may perform the first three operations without
providing this certificate. In particular, a successful stochastic search
does not establish global optimality.
Existing \proglang{R} software provides complementary functionality. The
\pkg{validate} infrastructure treats validation rules and their evaluation
results as computational objects \citep{validate2021}. The \pkg{editrules}
package represents numerical and categorical edits and provides facilities
for manipulating and evaluating them \citep{editrules}. Mixed-integer
formulations provide a route from such constraints to error localization
and correction \citep{deJonge2014}. These approaches motivate a comparison
separating rule agreement, success in constructing admissible records, and
modification cost. The empirical comparator used here is a documented
\pkg{editrules}-based mixed-integer linear programming (MILP)
implementation; conclusions concern this implementation and configuration.
The main contribution of \pkg{SSPICE} is a common structural representation
linking dependency specifications, preparation, localized error detection,
donor-based replacements, and record checking. Its finite stochastic search
aims to find admissible corrections without solving a MILP for every
record. The application evaluates the resulting trade-off through
admissibility, modification counts, and computational effort.
Section~\ref{sec:workflow} follows a small questionnaire through the
complete workflow. Section~\ref{sec:case-study} introduces the Flash
Eurobarometer case study, its metadata, and the synthetic data.
Section~\ref{sec:application} presents the comparison with the
\pkg{editrules}-based MILP workflow. Section~\ref{sec:discussion} discusses
the findings and reproducibility. Appendices~\ref{sec:use}
and~\ref{sec:implementation} retain the public-interface examples and
correction-engine details.


\section{A step-by-step workflow}
\label{sec:workflow}

This section illustrates the general workflow through a five-question 
survey about participation in a training activity, from questionnaire 
instructions to metadata, graph construction, formal rules, checking, 
correction, and final diagnostics. The questionnaire provides a compact 
example of field applicability, conditional presence, and semantic 
consistency, which also arise in structured register data. The records 
and repairs illustrate the specification; measured results are reported 
in Section~\ref{sec:application}. An identifier and an end marker are 
technical fields. Multiple-response and compound questions can occupy 
several dataset columns.

\subsection{The questionnaire}
\label{sec:example-questionnaire}

The questionnaire is specified before introducing its machine-readable representation. Question Q1 determines whether Q2--Q4 apply. Question Q3 offers two alternative ways of reporting expenditure, and its no-expenditure answer skips Q4. Question Q5 is asked on every response path.
\begin{table}[htbp]
\centering
\small
\begin{tabular}{p{0.11\linewidth}p{0.45\linewidth}p{0.34\linewidth}}
\toprule
Question & Wording and responses & Instructions\\
\midrule
Q1 & Did you participate in the activity? Yes (10); No (21). & Yes: continue to Q2. No: go to Q5.\\
Q2 & Which information sources did you use? Website; office. Select at least one; multiple answers allowed. & Continue to Q3.\\
Q3 & Report either no expenditure or the amount spent. & No expenditure: go to Q5. Amount reported: continue to Q4.\\
Q4 & Allocate expenditure between course fees and other costs, as two percentages. & Both percentages are required and must sum to 100. Continue to Q5.\\
Q5 & Would you consider another activity? Yes (1); No (2). & End of questionnaire.\\
\bottomrule
\end{tabular}
\caption{Fictitious questionnaire.}
\label{tab:five-questions}
\end{table}
The dataset columns are \texttt{PART} for Q1; \texttt{WEB} and \texttt{OFFICE} for Q2; \texttt{NOEXP} and \texttt{AMOUNT} for Q3; \texttt{FEE} and \texttt{OTHER} for Q4; and \texttt{AGAIN} for Q5. Selected Q2 options are coded 1 and unselected options are missing. The no-expenditure flag is 1 when selected. The two Q3 alternatives are mutually exclusive. Inactive fields are missing, represented by \texttt{NA} in R. The record key is \texttt{ID}, and \texttt{END} is a technical marker equal to 1.
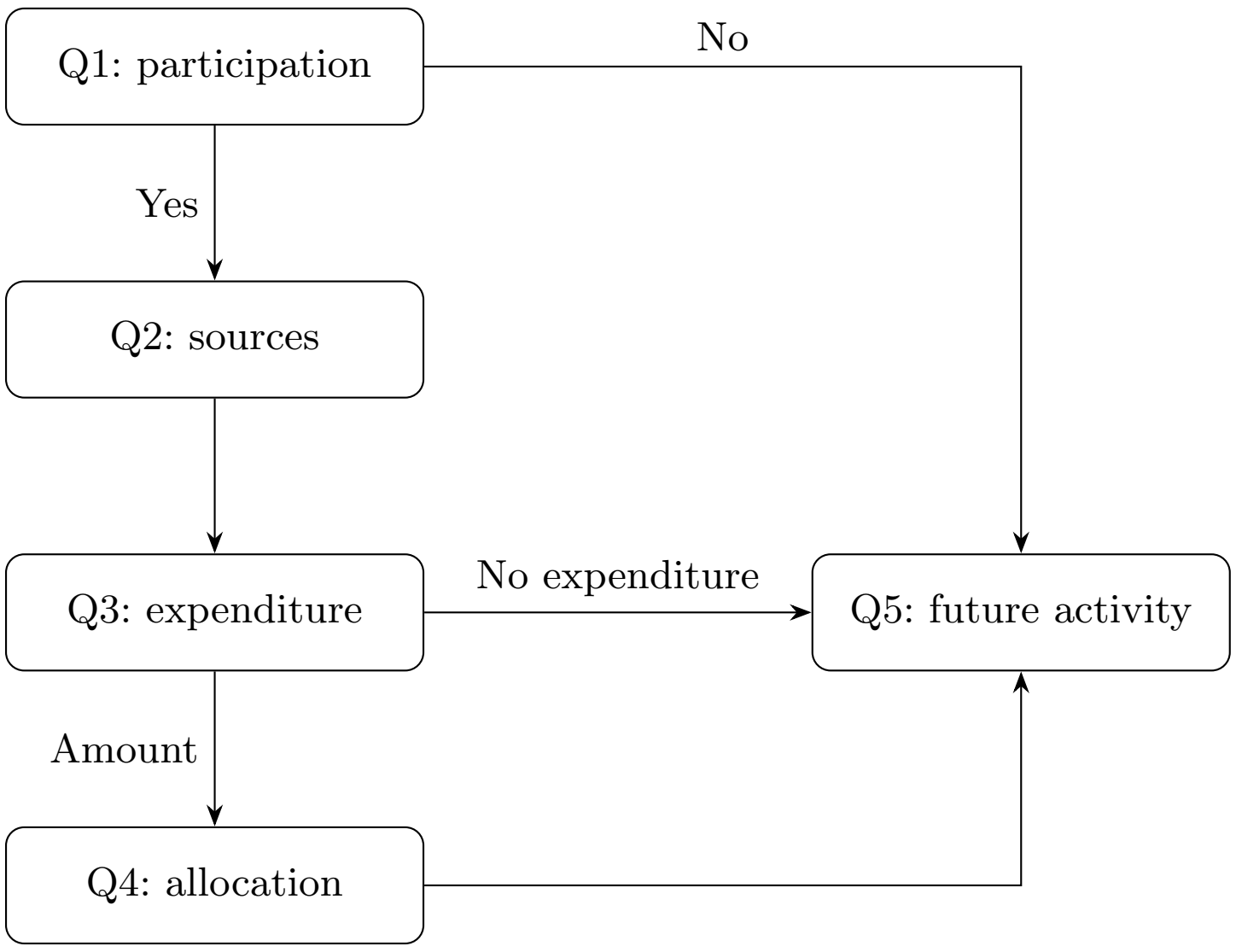
\begin{figure}[htbp]
\centering
\begin{tikzpicture}[>=Stealth,node distance=12mm and 16mm,every node/.style={font=\small},q/.style={draw,rounded corners,align=center,text width=30mm,minimum height=9mm}]
\node[q] (q1) {Q1: participation};
\node[q,below=of q1] (q2) {Q2: sources};
\node[q,below=of q2] (q3) {Q3: expenditure};
\node[q,below=of q3] (q4) {Q4: allocation};
\node[q,right=30mm of q3] (q5) {Q5: future activity};
\draw[->] (q1)--node[left]{Yes}(q2);
\draw[->] (q2)--(q3);
\draw[->] (q3)--node[left]{Amount}(q4);
\draw[->] (q4)-|(q5);
\draw[->] (q3)--node[above]{No expenditure}(q5);
\draw[->] (q1.east)-|node[pos=.25,above]{No}(q5.north);
\end{tikzpicture}
\caption{Questionnaire routing.}
\label{fig:questionnaire-routing}
\end{figure}
This diagram describes instructions at the question level. The SSPICE graph below has a different resolution: Q2 is contracted into a logical-group node, Q3 into an alternative-group node, and Q4 retains two variables. The allocation constraint is a semantic edit, not a routing instruction.

\subsection{Routing metadata and item mapping}
\label{sec:example-routing}

The headerless routing file translates variable order, domains, groups, and jumps into semicolon-separated rows. The example uses the following specification:
\begin{lstlisting}[basicstyle=\ttfamily\small,frame=single]
ID;1;1;9999;0;0;.;.
PART;2;1;2;0;1;2;AGAIN
WEB;1;1;1;1;0;.;.
OFFICE;1;1;1;1;0;.;.
NOEXP;1;1;1;-1;98;.;AGAIN
AMOUNT;1;0;100000;-1;0;.;.
FEE;1;0;100;0;0;.;.
OTHER;1;0;100;0;0;.;.
AGAIN;2;1;2;0;0;.;.
END;1;1;1;0;0;.;.
\end{lstlisting}
The first six fields are the variable name, number of represented categories, lower and upper structural bounds, logical-group identifier, and number of jump pairs. The remaining fields specify a triggering category and target, with additional pairs when necessary. A zero in field 6 means ordinary continuation. An unconditional jump uses 98, an empty triggering category, and a target. Thus, \texttt{NOEXP} jumps to \texttt{AGAIN} independently of a numeric amount. Its group membership will subsequently transfer the appropriate transition to the canonical XOR node.
The positive group label 1 joins \texttt{WEB} and \texttt{OFFICE}; the negative label $-1$ joins \texttt{NOEXP} and \texttt{AMOUNT}. Group members occupy consecutive rows. The two percentage fields and \texttt{AMOUNT} have one structural presence state each, rather than a separate branch for every possible numeric value. Their interval declarations do not make routing checks a general numeric-range validator.
The observed codes of \texttt{PART} are 10 and 21, whereas its structural codes are 1 and 2. A separate comma-separated file specifies the correspondence:
\begin{lstlisting}[basicstyle=\ttfamily\small,frame=single]
varname,item_route,item_dataset
PART,1,10
PART,2,21
\end{lstlisting}
The jump condition in the routing row is therefore 2, not 21. Questionnaire records and donors retain observed codes. Predicates on \texttt{PART} in VAUX or LEDIT metadata must also use the observed codes. Mapping translates categories for graph-based evaluation; it does not rewrite predicates or redefine arithmetic. For $n>1$ equidistant structural categories, the conversion to modal positions is
\begin{equation}
 d=\frac{b-a}{n-1},\qquad j(c)=1+\frac{c-a}{d},
\label{eq:modal-position}
\end{equation}
where $a,b$ are structural bounds and $c$ is the mapped structural code. A complete one-to-one mapping is required for each mapped variable. The same mapping must be used consistently throughout checking and export.

\subsection{Logical-group coarsening and DAG construction}
\label{sec:example-dag}

\begin{figure}[htbp]
\centering
\begin{tikzpicture}[>=Stealth,node distance=10mm and 15mm,every node/.style={font=\small},q/.style={draw,rounded corners,minimum width=20mm,minimum height=8mm}]
\node[q] (id) {ID};
\node[q,below=of id] (part) {PART};
\node[q,below=of part] (vor) {VOR1};
\node[q,below=of vor] (xor) {VXOR1};
\node[q,below=of xor] (fee) {FEE};
\node[q,below=of fee] (other) {OTHER};
\node[q,right=30mm of xor] (again) {AGAIN};
\node[q,below=of again] (end) {END};
\draw[->] (id)--(part);
\draw[->] (part)--node[left]{1}(vor);
\draw[->] (part.east)-|node[pos=.25,above]{2}(again.north);
\draw[->] (vor)--(xor);
\draw[->] (xor)--node[left]{2}(fee);
\draw[->] (xor)--node[above]{1}(again);
\draw[->] (fee)--(other);
\draw[->] (other)-|(again);
\draw[->] (again)--node[right]{1 or 2}(end);
\end{tikzpicture}
\caption{Canonical routing DAG.}
\label{fig:canonical-dag}
\end{figure}
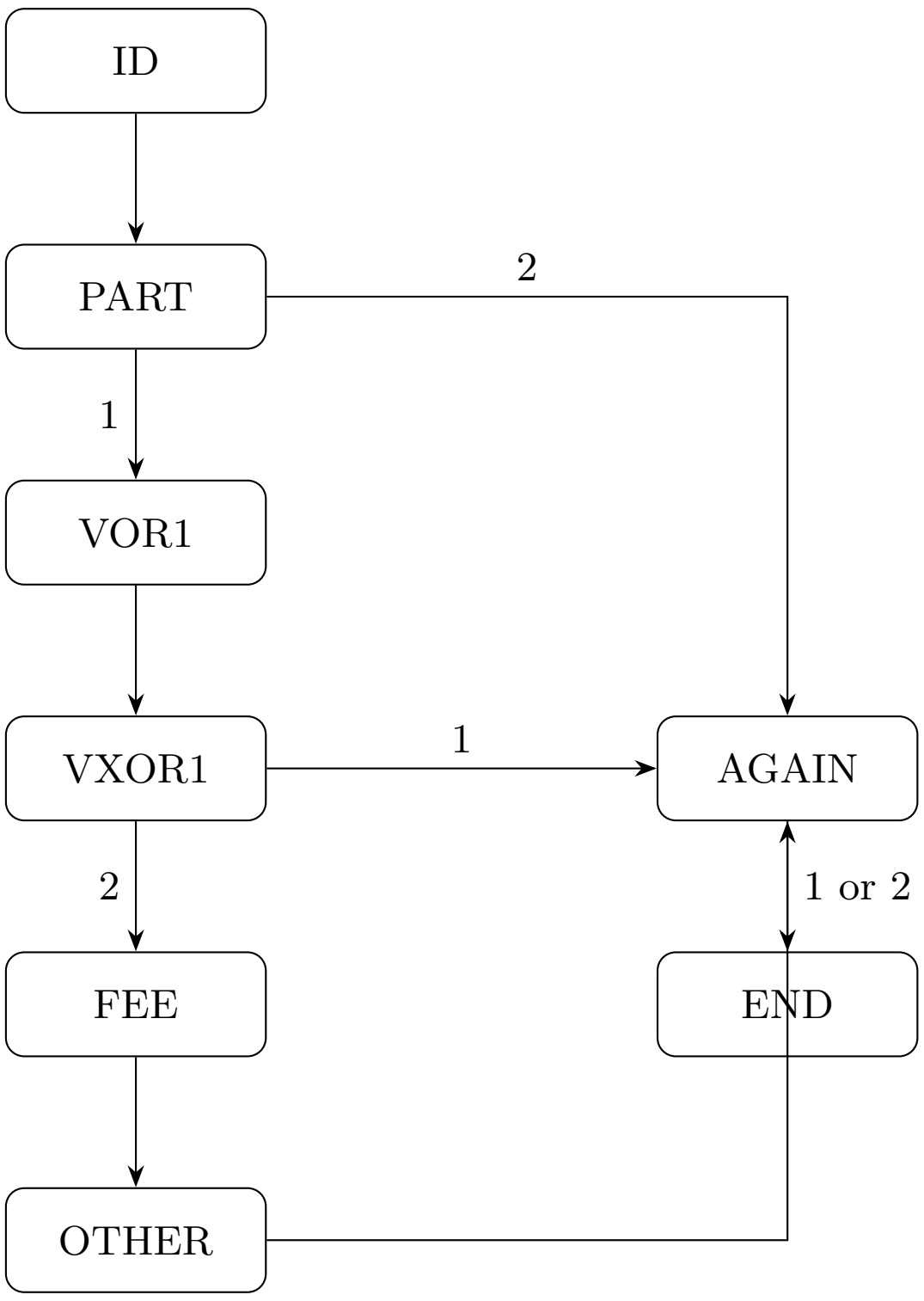

Before constructing the canonical representation, SSPICE coarsens the logical groups. Q2 becomes \texttt{VOR1}: at least one source must be selected when the question is active. OR activation is based on positive member values; the selected options are therefore coded 1. Since OR contraction does not preserve member-specific jumps, its members have ordinary continuation in this example.
Q3 becomes \texttt{VXOR1}. Category 1 represents only \texttt{NOEXP} being present, and category 2 represents only \texttt{AMOUNT} being present. A zero amount is present and therefore selects the amount branch. Both members missing represent an inactive group and are invalid when Q3 is required. Both present violate exclusivity and can cause strict XOR preparation to stop. This construction supports a quantitative member paired with a single-category qualitative member.
\begin{table}[htbp]
\centering
\small
\begin{tabular}{lll}
\toprule
Original columns & Canonical node & Meaning when active\\
\midrule
WEB, OFFICE & VOR1 & At least one positive selection\\
NOEXP, AMOUNT & VXOR1 & Exactly one nonmissing alternative\\
FEE, OTHER & Separate nodes & Both responses required on their path\\
\bottomrule
\end{tabular}
\caption{Canonical representation.}
\label{tab:canonical-groups}
\end{table}
The routing table can be read as a data frame or supplied through a configured file path:
\begin{lstlisting}[language=R,basicstyle=\ttfamily\small,frame=single]
routes <- read.table(
  "routing_file.csv", sep = ";", header = FALSE,
  na.strings = c("", "."), stringsAsFactors = FALSE
)
dag <- SSPICE::build_DAG(
  routing = routes, analyze = TRUE,
  stop_on_cycle = TRUE
)
dag$routes_grouped
dag$routes_numeric
dag$Bt
dag$graph_diagnostics
\end{lstlisting}
\texttt{build\_DAG()} receives routing metadata, not the item-mapping file. Its outputs include the grouped and numeric representations and the transposed incidence matrix \texttt{Bt}. The resulting transitions are illustrated in Figure~\ref{fig:canonical-dag}. Labels use structural codes.
The two \texttt{AGAIN} categories share the same destination; their modal distinction remains in the internal representation even though the figure combines them on one drawn connection. An acyclic graph can still encode incorrect survey instructions. Group targets, skipped variables, sources, isolated nodes, and representative records must therefore be inspected before correction.

\subsection{Auxiliary variables and logical edits}
\label{sec:example-derived}

Routing does not express every consistency requirement. Q4 additionally requires its two percentages to sum to 100. The following LEDIT specification accepts either both fields blank, for an inactive Q4, or an arithmetic total of 100:
\begin{lstlisting}[basicstyle=\ttfamily\small,frame=single]
LEDIT_TOTAL;2;FEE;;;BLANK;;;AND
LEDIT_TOTAL;2;OTHER;;;BLANK;;;NULL
LEDIT_TOTAL;1;FEE;;;;;;+
LEDIT_TOTAL;1;OTHER;;;;;;=100
\end{lstlisting}
Both categories 1 and 2 are accepted. A missing LEDIT category indicates that neither accepted condition was satisfied. For an active Q4, routing separately requires both fields to be present. This separation matters because LEDIT arithmetic replaces missing operands by zero: \texttt{FEE = 100} and missing \texttt{OTHER} can satisfy the arithmetic edit while still violating routing. First-match assignment makes the order of conditions relevant.
An auxiliary variable can summarize the expenditure amount without altering its observed value. For example, \texttt{VAUX\_BUDGET} distinguishes amounts below 1000 from amounts at least 1000:
\begin{lstlisting}[basicstyle=\ttfamily\small,frame=single]
VAUX_BUDGET;1;AMOUNT;;;;;;<1000
VAUX_BUDGET;2;AMOUNT;;;;;;>=1000
\end{lstlisting}
Unlike LEDIT arithmetic, a missing arithmetic operand in VAUX does not satisfy a condition. Consequently the budget category is missing when \texttt{AMOUNT} is missing. If this auxiliary variable is included as a routing node, its specification must make it active only on the amount branch; merely defining its categories does not establish that activation rule. Derived-variable definitions and their routing placement must agree.
Both metadata files have nine fields: derived-variable name, assigned category, operand variable, optional external-source name and linkage key, exact value, lower and upper interval bounds, and connector or comparison. External information can similarly define exogenous auxiliary variables. Its linkage key must be unique at the relevant observation level and cover the required records. An active exogenous category retains its source value during correction, while an inactive one may be blanked.
The workflow script \path{scripts/09_build_extended_DAG.R} prepares the logical-edit variables and the extended DAG used for initial checking and correction. Figure~\ref{fig:canonical-dag} shows the routing structure before this extension. The distinction between package functions and workflow scripts is described in Appendix~\ref{sec:use}.

\subsection{Domains and the induced Horn theory}
\label{sec:example-horn}

The canonical specification also produces variable domains and formal compatibility rules. In the GitHub project, \path{scripts/04_create_VARDOM_and_RULES.R} writes \path{VARDOM.dat}, \path{RULES.dat}, and \path{record_layout.csv}, together with inspectable CSV/RDS objects. The record layout connects exported fields to their representation. Exported categorical domains and predicates use the observed coding specified by the item mapping.
For example, the observed domain of \texttt{PART} contains 10 and 21, not the structural labels 1 and 2. Its response-dependent implications include
\begin{equation}
\begin{aligned}
 \texttt{PART}=10 &\Longrightarrow \texttt{VOR1\ present},\\
 \texttt{PART}=21 &\Longrightarrow \texttt{VOR1\ blank}
                    \land\texttt{VXOR1\ blank}\\
                 &\phantom{\Longrightarrow}\land\texttt{FEE\ blank}
                    \land\texttt{OTHER\ blank}
                    \land\texttt{AGAIN\ present}.
\end{aligned}
\label{eq:example-implications}
\end{equation}
These displayed implications explain the intended meaning and are not literal lines of the export syntax. The exported theory records the formal dependencies induced by the graph; \texttt{VARDOM} supplies their domain context. Semantic edits enter through their separately defined variables and accepted categories, rather than being inferred from the routing diagram alone.
The script \path{scripts/05_validate_horn_theory.R} assesses the induced theory through configured closure and minimality checks. The number of random tests, maximum seed size, and random seed determine the scope and reproducibility of these empirical checks; these are finite implementation checks. Metadata changes require regenerating the graph, domains, rules, and dependent checks.

\subsection{Structural analysis and compliant-data generation}
\label{sec:example-structural}

Structural analysis can be performed before processing observed records. It identifies sources and isolated nodes and examines graph partitions, path lengths, and node visitation. Path lengths describe routing traversal, with the unit stated as edges or visited nodes. Visitation counts describe the enumerated or sampled paths and depend on the sampling scheme; they are distinct from observed response rates. Limits on path enumeration control computation and must be retained with the analysis settings.
The GitHub workflow includes synthetic-data generation and admissible-pattern counting in Steps 07 and 08. Three objects must be distinguished: a path through the questionnaire, a canonical modal pattern, and a complete original record. Several categories may share a path, an OR state can correspond to several original selections, and a quantitative presence state can represent many amounts. Thus a count of canonical patterns need not equal the number of distinct original records.
For this questionnaire, a direct enumeration provides a transparent reference. With Q1 answered No, Q2--Q4 are blank and the two Q5 categories yield two original response patterns. With Q1 answered Yes, Q2 has three nonempty selection combinations. Q3 then has two alternatives. Treating every quantitative response only as present or absent gives
\begin{equation}
 N_{\mathrm{original,presence}}=2+3\times2\times2=14.
\label{eq:example-patterns}
\end{equation}
This reference count ignores distinct amount and percentage values. At the canonical level, the three Q2 selections collapse into one active OR state, giving $2+1\times2\times2=6$ patterns. Counts must therefore be compared at the same representation level.
Synthetic records generated from the DAG exercise response paths and provide controlled validation examples. Full admissibility additionally requires checking the semantic edits, including \texttt{FEE + OTHER = 100}.

\subsection{Preparing the dataset}
\label{sec:example-preparation}

Table~\ref{tab:example-data} introduces records in the original questionnaire representation. All have \texttt{END = 1}; that technical column is omitted from the table. The first three records supply admissible examples. The last three contain known violations: a skipped answer, an omitted required percentage, and an incorrect total.
\begin{table}[htbp]
\centering
\small
\setlength{\tabcolsep}{3pt}
\begin{tabular}{rrrrrrrrrl}
\toprule
ID & PART & WEB & OFFICE & NOEXP & AMOUNT & FEE & OTHER & AGAIN & Case\\
\midrule
1 & 10 & 1 & -- & -- & 200 & 60 & 40 & 1 & Admissible\\
2 & 10 & -- & 1 & 1 & -- & -- & -- & 2 & Admissible\\
3 & 21 & -- & -- & -- & -- & -- & -- & 1 & Admissible\\
4 & 21 & 1 & -- & -- & -- & -- & -- & 1 & Skipped Q2\\
5 & 10 & 1 & -- & -- & 200 & -- & 40 & 1 & Missing FEE\\
6 & 10 & 1 & -- & -- & 200 & 60 & 30 & 1 & Total 90\\
\bottomrule
\end{tabular}
\caption{Illustrative input records.}
\label{tab:example-data}
\end{table}
A dash denotes missingness. The original data are retained separately because preparation can contract logical groups and replace text with presence indicators. The identifier must remain unique and unchanged. Alphanumeric keys require consistent numeric encoding when the cleaning conventions would otherwise turn text into presence indicators.
\begin{lstlisting}[language=R,basicstyle=\ttfamily\small,frame=single]
raw <- data.frame(
  ID = 1:6, PART = c(10, 10, 21, 21, 10, 10),
  WEB = c(1, NA, NA, 1, 1, 1),
  OFFICE = c(NA, 1, NA, NA, NA, NA),
  NOEXP = c(NA, 1, NA, NA, NA, NA),
  AMOUNT = c(200, NA, NA, NA, 200, 200),
  FEE = c(60, NA, NA, NA, NA, 60),
  OTHER = c(40, NA, NA, NA, 40, 30),
  AGAIN = c(1, 2, 1, 1, 1, 1), END = 1
)
prepared <- SSPICE::prepare_data(raw, dag)$data
\end{lstlisting}
\texttt{prepare\_data()} does not apply the categorical item mapping to rewrite \texttt{PART}. The mapping is supplied at the checking boundary. In the full workflow, the configured auxiliary and logical-edit metadata additionally produce the corresponding prepared and extended objects. These project steps are distinct from the routing-only public call above.

\subsection{Checking and localizing violations}
\label{sec:example-check}

The routing-only check uses the prepared representation, canonical routing, incidence matrix, identifier, and mapping file:
\begin{lstlisting}[language=R,basicstyle=\ttfamily\small,frame=single]
checked <- SSPICE::routing_check(
  prepared, dag$routes_numeric, dag$Bt, "ID",
  "items_mapping.csv", "."
)
checked$full_report
checked$summary_by_rec
checked$summary_by_var
\end{lstlisting}
The detailed report identifies record keys, affected variables, routing variables, error codes, and messages. A skipped positive selection in record 4 becomes a canonical OR-group routing violation. Record 5 omits a required field. Record 6 illustrates the limit of routing-only checking: both percentage fields are present on the correct path, but their total violates the separately specified LEDIT. Consequently it must be checked against the extended specification to detect that semantic inconsistency.
\begin{table}[htbp]
\centering
\small
\begin{tabular}{rlll}
\toprule
ID & Requirement & Expected diagnostic & Specification\\
\midrule
4 & Q2 must be skipped & Inactive VOR1 filled & Routing\\
5 & Q4 requires FEE & Required response missing & Routing\\
6 & Percentages total 100 & LEDIT\_TOTAL unassigned & Extended\\
\bottomrule
\end{tabular}
\caption{Expected error localization.}
\label{tab:expected-localization}
\end{table}
Table~\ref{tab:expected-localization} summarizes the expected diagnoses. Extended reports can distinguish \texttt{ROUTING} from \texttt{LOGICAL\_EDIT} through \texttt{violation\_source}; routing-only reports omit that field. Canonical group localization does not by itself identify which original option should be changed. The original data and group definitions are therefore retained for interpretation.
The number of inconsistent records is the number of distinct reported keys, not necessarily the row count of \texttt{summary\_by\_rec}, which groups by key and message. Variable summaries reveal repeated problems that may indicate an incorrect metadata specification rather than independent response errors. Known injected errors permit a supervised localization assessment only when the reference matches the actual records and constraints.

\subsection{Correction with a fixed donor pool}
\label{sec:example-correction}

The full correction workflow first checks the extended input and partitions it into initially admissible \texttt{EXACT} records and \texttt{ERRONEOUS} records. Exact records remain unchanged and define a fixed donor pool. If a pilot limit is used, it is applied after partitioning. The six records illustrate the correction inputs and targets; the substantive donor application is presented in Section~\ref{sec:application}.
The GitHub workflow is configured through \path{scripts/00_config.R}, followed by the extended-DAG and correction steps:
\begin{lstlisting}[language=R,basicstyle=\ttfamily\small,frame=single]
source("scripts/00_config.R")
source("scripts/09_build_extended_DAG.R")
source("scripts/10_correct_data.R")
\end{lstlisting}
These calls refer to the GitHub workflow scripts, run from the project directory with the example's metadata and paths configured. Direct use of the exported \texttt{correct\_data()} function requires supplying the prepared inputs, compatible DAG, donor pool, mapping, immutable variables, and controls, as illustrated in Appendix~\ref{sec:use}.
Conditional replacement distributions are prepared from exact donors using strata and immediate-predecessor information, with configured minimum counts and fallbacks. Stochastic local proposals are evaluated using simulated-annealing acceptance. The identifier remains fixed. Other frozen variables and frozen strata must be specified explicitly, and exogenous auxiliary variables have their own activity-dependent restrictions.
For interpretation, hold participation and the selected Q3 alternative fixed. Then record 4 needs an inactive source group to become blank; record 5 requires a fee percentage compatible with the total; and record 6 requires an allocation satisfying the edit. Table~\ref{tab:correction-targets} expresses candidate repairs in the original response fields.
\begin{table}[htbp]
\centering
\small
\begin{tabular}{rp{0.25\linewidth}p{0.28\linewidth}p{0.27\linewidth}}
\toprule
ID & Original inconsistency & Illustrative repair & Required final state\\
\midrule
4 & WEB present on skipped path & Blank skipped source responses & VOR1 inactive\\
5 & FEE missing, OTHER = 40 & Set FEE to 60 & Both present; total 100\\
6 & FEE = 60, OTHER = 30 & Set OTHER to 40 & Both present; total 100\\
\bottomrule
\end{tabular}
\caption{Illustrative correction targets.}
\label{tab:correction-targets}
\end{table}
Other editable-field choices can yield different admissible repairs. The prepared output uses canonical groups, so reconstruction of original group members requires an explicit export policy. For quantitative fields, the proposed numerical values must satisfy the arithmetic edit as well as the structural presence requirements. The repairs in the table are admissible targets; their attainment depends on the supported proposals and donor values.
The result object provides \texttt{corrected\_data}, \texttt{record\_summary}, \texttt{unresolved\_records}, \texttt{final\_routing\_check}, and \texttt{donor\_diagnostics}, together with effective settings. The \texttt{record\_summary\$resolved} field records the internal outcome; final admissibility is assessed through the checks described next. Larger runs can use record-level parallelism, batches, and compatible checkpoint resumption. Initial-check cache reuse is separate from resuming correction batches. A finite search may leave records unresolved.

\subsection{Final diagnostics and interpretation}
\label{sec:example-diagnostics}

The final assessment compares original and corrected records in the same representation. The workflow script \path{scripts/11_correction_quality_report.R} writes HTML, RDS, and CSV reports for the selected run. Its original extended inputs, output directory, and settings must match correction. The reporting function uses a supplied final check or the check stored in the correction result; it does not automatically perform a new independent validation.
Final checks establish agreement with the declared constraints, while modification counts measure the intervention on the data. Accuracy relative to true responses requires a separate reference. Section~\ref{sec:comparison-protocol} defines the modification-cost criterion used in the comparison.
\begin{table}[htbp]
\centering
\small
\begin{tabular}{p{0.30\linewidth}p{0.61\linewidth}}
\toprule
Question & Evidence\\
\midrule
Were errors resolved? & Per-record resolved status and final violations\\
What changed? & Changed records and cells; fills, blanks, and mode changes\\
What remains unresolved? & Record keys and residual routing or edit violations\\
Were restrictions respected? & Identifier, immutable-variable, and exogenous-variable audits\\
What did computation require? & Recorded elapsed times, workers, batches, and cache reuse\\
\bottomrule
\end{tabular}
\caption{Final diagnostic checks.}
\label{tab:diagnostic-checks}
\end{table}
The percentage of changed cells uses the report's \texttt{editable\_cells} denominator: distinct processed identifiers multiplied by columns that are neither identifiers nor marked immutable in the variable profile. This need not equal the number of active questions or original fields, because prepared and derived columns can contribute. Comparisons require consistent representations and immutable settings.
For eligible changed qualitative base variables, supplied donors allow post hoc distribution summaries. The selected value's probability mass and entropy describe the reconstructed distribution at the final record. They are not correctness probabilities or confidence intervals, and do not replay actual proposals or restore custom priors and domain overrides. Quantitative structural-action labels must not be interpreted as categorical uncertainty scores.
The reproducibility record therefore retains the questionnaire specification, routing and mapping files, auxiliary and edit definitions, original and prepared data, donor provenance, effective controls, seed, final checks, and unresolved cases. Together these objects make the route from questionnaire instructions to each correction inspectable.


\section{Case study: Flash Eurobarometer 525}
\label{sec:case-study}\label{sec:application}

\subsection{Questionnaire and scope}
\label{sec:case-questionnaire}

The case study is based on Flash Eurobarometer 525, \emph{Monitoring
the level of financial literacy in the EU}, March--April 2023, using
the basic bilingual questionnaire identified by GESIS study number
ZA7985 \citep{FL525Questionnaire}. The questionnaire supplies the
substantive structure from which the editing metadata were derived.
This application illustrates the general framework on survey data; the
framework also accommodates statistical and administrative register
records whose dependencies can be expressed through the same
structural metadata and edit definitions. The observations used in the
experiment are 30,000 synthetic records, rather than respondent
microdata from the Eurobarometer survey. The instrument combines
demographic and eligibility questions with questions on financial
knowledge, attitudes, financial products, income, employment, and
household characteristics. It includes conditional questions, early
interview termination, multiple-response items, and special response
codes. These features require distinguishing an unselected option, a
structurally skipped response, and an omitted required answer. The
application translates these instructions into explicit routing,
domains, auxiliary definitions, and logical edits. Numerical bounds,
local-code representations, and compound-response encodings are
operational choices documented in the metadata. The experiment
evaluates consistency relative to that implemented specification. It
does not evaluate financial literacy in the EU or reproduce the
survey's population distributions.

\subsection{Record representation and metadata files}
\label{sec:case-metadata}

The original data table has 73 columns: 71 response fields, the unique
key \code{ID\_RECORD}, and the technical marker \code{END\_INTERVIEW}.
Multiple-response questions occupy separate binary columns. When such
a question is administered, 1 denotes selection and 0 denotes
nonselection; a blank denotes absence of a recorded value. This differs from Q2 in
Section~\ref{sec:workflow}, where unselected options were blank. Three
auxiliary variables are derived at runtime: \code{VAUX\_AGE},
\code{VAUX\_D3B}, and \code{VAUX\_NAT}. Five logical-edit variables
are also derived to encode nationality conditions, permitted binary
values, education codes, and other logical consistency requirements.
None is
stored as an original response column or charged as a response
modification.
\begin{table}[htbp]
\centering\small
\begin{tabular}{p{0.38\linewidth}p{0.54\linewidth}}
\toprule
Metadata & Role in the application\\
\midrule
Routing specification & Variable order, structural domains, groups,
and jumps; 76 rows before adding logical edits.\\
Auxiliary definitions & Definitions of the three auxiliary variables;
89 metadata rows.\\
Logical-edit definitions & Definitions of the five logical-edit
variables; 288 metadata rows.\\
Category mapping & 90 observed-to-structural category
correspondences for 15 variables.\\
Variable dictionary & Names, roles, meanings, and observed
domains of the original and auxiliary fields.\\
\bottomrule
\end{tabular}
\caption{FL525 metadata.}
\label{tab:fl525-metadata}
\end{table}
The base routing table contains the 73 original fields and three
auxiliary nodes. Adding five logical-edit nodes gives the 81-node
representation used by the correction run. All routing group
identifiers are zero: multiple-response constraints are expressed
through their component fields and logical edits, without OR or XOR
contraction. The fields \code{D12} and \code{DX4} use local codes.
Their internal editing representation distinguishes presence from
absence, while the corrected data retain the original code format.
If a correction introduces a previously missing local code, an
observed code is sampled from the initially valid donors.
Consequently, structural consistency does not determine the
substantive correctness of that newly supplied code.

\subsection{Routing and auxiliary-variable examples}
\label{sec:case-routing}

Age provides a direct connection between the questionnaire and its
metadata. The questionnaire terminates the interview when age is below
15. The auxiliary definition assigns category 1 to ages
15--120 and category 2 to ages 0--14:
\begin{lstlisting}[basicstyle=\ttfamily\small,frame=single]
VAUX_AGE;1;D1;;;;15;120;NULL
VAUX_AGE;2;D1;;;;0;14;NULL
\end{lstlisting}
The corresponding routing rows make category 2 jump to the technical
end marker:
\begin{lstlisting}[basicstyle=\ttfamily\small,frame=single]
D1;1;0;120;0;0
VAUX_AGE;2;1;2;0;1;2;END_INTERVIEW
\end{lstlisting}
Trailing empty columns are omitted from this excerpt. The age
threshold comes from the questionnaire; the upper bound of 120 is the
implemented domain choice. A changed age requires recomputing
\code{VAUX\_AGE} before assessing the resulting path. Nationality and
residency introduce further dependencies. \code{VAUX\_D3B} determines
whether the detailed nationality block is reached from the recorded
nationality indicators. \code{VAUX\_NAT} summarizes the subsequent
nationality conditions and directs the record either to \code{D12}, to
the residency question, or to interview termination. These definitions
turn conditions involving several response columns into routing
states. Employment supplies a second compact example. The main status
variable \code{D5A} selects the relevant follow-up; completed
follow-ups then rejoin at \code{D13}:
\begin{lstlisting}[basicstyle=\ttfamily\small,frame=single]
D5A;5;1;5;0;4;2;D5C;3;D5D;4;D5E;5;D13
D5B;6;1;6;0;98;;D13
D5C;8;1;8;0;98;;D13
D5D;5;1;5;0;98;;D13
D5E;6;1;6;0;0
\end{lstlisting}
The first \code{D5A} category follows ordinary continuation to
\code{D5B}; the remaining categories use explicit jumps. The metadata
therefore describe both the fields that must be present on a selected
branch and those that must remain blank. The routing DAG comprises 76
nodes and 218 modal arcs. Using \code{count\_admissible\_patterns()},
the exact number of routing-compatible modal paths is
$21\,673\,749\,168\,951\,477\,019\,869\,233$, approximately $2.17
\times 10^{25}$. This count distinguishes response modalities even
when they follow the same sequence of questions and quantifies the
combinatorial size of the routing space underlying the correction
problem.

\subsection{Logical edits and observed category codes}
\label{sec:case-edits}

The five logical-edit variables complement routing. \code{LEDIT\_D3A}
and \code{LEDIT\_D3B} encode conditions on the nationality blocks.
\code{LEDIT\_BINARY} checks the allowed binary values while
accommodating missingness. \code{LEDIT\_D4} accepts the implemented
numerical range or the special codes for education status,
nonresponse, and refusal. All logical-edit outcomes are recomputed
from the base responses and evaluated together with the routing
requirements. Both correction procedures use the combined
specification.
\par
Observed special codes remain distinct from blanks. For example, the
mapping for \code{Q1} assigns structural category 6 to the observed
code 998, meaning ``Don't know.'' A recorded 998 is therefore a
response category, whereas an empty cell is missing. Both methods use
the same observed-code and blank conventions.

\subsection{Synthetic data and controlled alterations}
\label{sec:case-data}

The synthetic records were generated from the questionnaire metadata,
including variable domains, routing, and logical-edit definitions.
The pre-alteration reference is retained to identify the changes
introduced into the editing input.
Direct comparison of input and reference
identifies 67,064 altered response cells across 10,500 records, or
35\% of the dataset. Every observed alteration replaces a nonblank
reference value with a blank input value. The alterations affect 35 of
the 71 response fields, with between 1 and 30 changed responses per
selected record. The largest observed alteration count is therefore
below half of the 71 response fields. The remaining 19,500 records are
unchanged relative to the reference. These counts describe the
controlled alterations; initial admissibility is assessed separately
against the definitive common specification of domains, routing, and
logical edits. Table~\ref{tab:alteration-counts} reports the complete
alteration distribution.
\begin{table}[htbp]
\centering\small
\begin{tabular}{rrr}
\toprule
Altered responses per record & Records & Altered cells\\
\midrule
0 & 19,500 & 0\\
1 & 2,105 & 2,105\\
2 & 2,168 & 4,336\\
3 & 1,911 & 5,733\\
5 & 1,444 & 7,220\\
10 & 1,024 & 10,240\\
15 & 738 & 11,070\\
20 & 477 & 9,540\\
25 & 434 & 10,850\\
30 & 199 & 5,970\\
\addlinespace
Total & 30,000 & 67,064\\
\bottomrule
\end{tabular}
\caption{Observed synthetic alterations.}
\label{tab:alteration-counts}
\end{table}
Missing values also represent a possible outcome of a preceding
editing stage in which observed values identified as erroneous are
blanked before imputation. The experimental setting therefore also
covers the subsequent correction task in such a workflow. It does
not assess the accuracy of the preceding error-identification and
blanking stage.

\subsection{Examples from the synthetic records}
\label{sec:case-records}

Table~\ref{tab:fl525-records} extracts selected fields from the actual
input and reference data. Record 1 has five introduced blanks,
including \code{Q3}, \code{DX2B}, and \code{D22}. Record 2 has a
single introduced blank in \code{Q12}. Record 3 is unchanged. The
table shows only three selected fields; the record-level alteration
count refers to all 71 response fields.
\begin{table}[htbp]
\centering\small
\begin{tabular}{rllrrr}
\toprule
ID & Version & Altered fields & Q3 & Q12 & D22\\
\midrule
1 & Reference & -- & 4 & 3 & 3\\
1 & Input & 5 & -- & 3 & --\\
2 & Reference & -- & 4 & 1 & 2\\
2 & Input & 1 & 4 & -- & 2\\
3 & Reference/input & 0 & 1 & 2 & 2\\
\bottomrule
\end{tabular}
\caption{Selected synthetic response fields.}
\label{tab:fl525-records}
\end{table}
A dash denotes a blank or a nonapplicable alteration count. An
introduced blank may remove either a selected option or a recorded
nonselection. Editing therefore concerns the completeness of the
administered responses as well as the presence of positive selections.

\subsection{Initial validation and the donor partition}
\label{sec:case-partition}

The complete initial checks identify 16,226 admissible records and
13,774 inadmissible records, respectively 54.09\% and 45.91\% of the
input. Table~\ref{tab:initial-partition} reports this common validation
partition, which determines correction eligibility.
\begin{table}[htbp]
\centering\small
\begin{tabular}{lrr}
\toprule
Initial validation & Records & Share (\%)\\
\midrule
Admissible & 16,226 & 54.09\\
Inadmissible & 13,774 & 45.91\\
\addlinespace
Total & 30,000 & 100.00\\
\bottomrule
\end{tabular}
\caption{Initial admissibility of the editing input.}
\label{tab:initial-partition}
\end{table}
The initial partition is verified by the common incompatibility and
Horn checks. Counts of failed requirements and counts of inconsistent
records describe different quantities. The 16,226 initially admissible
records form the fixed donor pool for \pkg{SSPICE}; only the 13,774
inadmissible records are submitted for correction. The same partition
is used by the comparator. Both procedures are evaluated on the same
editing input and definitive validation specification. Neither method
receives the pre-alteration reference or the alteration log as a
correction input; these are retained solely for ex post evaluation.
Final resolution is assessed against the full common specification.

\section{Comparative evaluation with editrules}
\label{sec:comparison}

\subsection{Evaluation criteria and common protocol}
\label{sec:comparison-protocol}

The experiment compares SSPICE 0.1.0 with a custom editing procedure
that represents categorical constraints using \pkg{editrules} 2.9.6
and solves them using \pkg{lpSolveAPI} 5.5.2.0-17.11. Both procedures
receive the same input responses and metadata. Their initial
admissibility classifications agree for every record, giving the
partition in Section~\ref{sec:case-partition}. The existing SSPICE
correction is retained; the MILP procedure is evaluated using that
same definitive specification.
\par
Let $x^{(0)}$ denote an input record, $g(x)$ its recomputed auxiliary
and logical-edit representation, and $\mathcal A$ the set satisfying
the prescribed domains, routing, and semantic requirements. A record
is resolved when it was initially inadmissible and its final responses,
after recomputation of $g(x)$, belong to $\mathcal A$. Correction
coverage uses all 13,774 initially inadmissible records as its
denominator. Modification cost counts changes in the 71 original
response fields:
\begin{equation}\label{eq:hamming}
 C(x,x^{(0)})=\sum_{j\in\mathcal R}
 \mathbf{1}\{x_j\ne x_j^{(0)}\},\qquad |\mathcal R|=71.
\end{equation}
Two blanks compare equal. Filling a blank, blanking a present value,
and replacing one present value by another each count once.
Identifiers, the technical end marker, and deterministically
recomputed variables are excluded. Local text codes are compared in
their original representation, and numerical formatting is normalized.
The minimum-change problem targeted by the comparator is
\begin{equation}\label{eq:minimum-change}
 \min_{x\in\mathcal A} C(x,x^{(0)}),
\end{equation}
subject to the immutable fields and its categorical representation.
Modification costs are compared on the same records successfully
corrected by both procedures.
\subsection{SSPICE configuration}
\label{sec:comparison-sspice}

SSPICE uses the fixed pool of 16,226 initially admissible records.
All 13,774 inadmissible records are processed with six workers,
batches of 100 records, seed 20261201, and at most 150 iterations per
record. These batches distribute records across workers; they do not
partition the questionnaire. Search stops early when no violations
remain. The technical end marker is immutable, no strata are used,
and corrected records are not added to the pool.
\par
Replacement values are proposed from empirical category distributions
conditional on predecessor information, with less restrictive
fallbacks when needed. The method does not copy an entire response
block from a single donor. Auxiliary and logical-edit values are
recomputed as candidate responses change. The correction settings in
Table~\ref{tab:sspice-controls} make the directional change penalties
explicit; they differ from the common unit cost in
Equation~\ref{eq:hamming}. Appendix~\ref{sec:implementation} describes
the score and acceptance rule.
\begin{table}[htbp]
\centering\small
\begin{tabular}{p{9cm}l}
\toprule
Setting & Value\\
\midrule
Maximum iterations per record & 150\\
Parallel workers; batch size & 6; 100\\
Random seed & 20261201\\
Imputation; strata & Donor; none\\
Reuse of completed batches & No\\
Routing, logical-edit, auxiliary weights & 1, 1, 1\\
Change-distance weight & 2\\
Fill, blank, replacement penalties & 1, 2, 3\\
Local look-ahead weight & 0.5\\
Initial temperature & Automatic\\
Final temperature; cooling fraction & $10^{-4}$; 0.90\\
Candidate modalities per node & 10\\
Nodes explored per iteration & 1\\
Logical repair: evaluations; changed fields & 1,000; 2\\
Logical repair beam width & 10\\
Minimum donors; marginal fallback & 1; enabled\\
Gate-flip filled-share threshold & 0.5\\
Freeze stratum variables & Yes\\
\bottomrule
\end{tabular}
\caption{SSPICE correction controls.}
\label{tab:sspice-controls}
\end{table}

\subsection{Construction of the MILP comparator}
The complete questionnaire is represented jointly in one model per
record, without partitioning its variables. The comparator translates the routing and deterministic definitions into
categorical constraints represented by a \pkg{editrules} \code{editarray}.
It uses explicit levels for blanks, preserving their role in routing. Derived
variables and intermediate circuit nodes are constrained by their definitions;
they cannot be freely adjusted to bypass a failed edit. The record identifier
and interview-end marker are fixed. The resulting representation has 626
original, derived, and circuit variables and 5,445 rule expressions.
A custom adapter converts this constraint representation to a sparse binary
model for \pkg{lpSolveAPI} \citep{lpSolveAPI}. For each categorical variable $v$
and level $k$, a binary indicator $z_{vk}$ satisfies
$\sum_k z_{vk}=1$. A forbidden joint category pattern is excluded by a linear
inequality over the corresponding indicators. The model contains 4,394 binary
variables, 5,445 constraints, and 57,746 nonzero coefficients. It is built once
per worker; the record-specific objective updates the coefficients of the
observed response levels. With 71 response fields the objective can be written
\begin{equation}\label{eq:milp}
 71-\sum_{j\in\mathcal R} z_{j,k_j^{(0)}},
\end{equation}
which is the number of changed response modes. Derived and circuit variables
have zero cost. Two local-code fields, \code{D12} and \code{DX4}, are represented
by presence or absence; an added presence receives a code from the original
valid donors. Exported cell counts are also checked directly.
The comparator uses six workers, batches of 100 records, seed 20261201, and a nominal solver limit of 30 seconds per record. The solver can select admissible domain values absent from the donor pool, whereas donor support influences the stochastic proposals of \pkg{SSPICE}.
This is an \pkg{editrules}-based constraint model solved by a custom reusable
MILP adapter. It does not call \code{errorLocalizer\_mip()} separately for each
record. Performance conclusions therefore concern this implementation and
solver configuration, not every possible use of \pkg{editrules} or MILP.

\subsection{Agreement checks and outcome definitions}
\par
Final checks are applied to the corrected original responses after
recomputing derived values. The SSPICE and editrules checks agree on
all input and final MILP records. They also agree on 1,000 perturbed
configurations, accepting 83 and rejecting 917. These checks provide
empirical agreement on the evaluated configurations, rather than a
proof over every possible record.

\subsection{Resolution, time, and overlapping successes}
\label{sec:comparison-resolution}

Table~\ref{tab:main} reports the verified outcomes. SSPICE corrects
all initially inadmissible records; the MILP procedure corrects
12,998, leaving 776 unresolved. Correction coverage is therefore
100\% and 94.37\%, respectively. Neither procedure changes the 16,226
initially admissible records or introduces regressions.
\begin{table}[htbp]
\centering\small
\begin{tabular}{lrr}
\toprule
Measure & SSPICE & MILP\\
\midrule
Input records & 30,000 & 30,000\\
Initially inadmissible & 13,774 & 13,774\\
Resolved records & 13,774 & 12,998\\
Unresolved records & 0 & 776\\
Correction coverage (\%) & 100.00 & 94.37\\
Regressions & 0 & 0\\
Initially admissible records changed & 0 & 0\\
Modified response cells, all records & 101,943 & 68,499\\
\bottomrule
\end{tabular}
\caption{Verified correction outcomes.}
\label{tab:main}
\end{table}
The successful MILP records form the complete common-success subset.
There are 776 records corrected only by SSPICE, none corrected only
by MILP, and none unresolved by both. Accordingly, the full-output
modification totals in Table~\ref{tab:main} refer to different numbers
of successful corrections. The paired cost analysis below controls
for this difference.

\begin{table}[htbp]
\centering\small
\begin{tabular}{lrrr}
\toprule
 & MILP resolves & MILP unresolved & Total\\
\midrule
SSPICE resolves & 12,998 & 776 & 13,774\\
SSPICE unresolved & 0 & 0 & 0\\
\midrule
Total & 12,998 & 776 & 13,774\\
\bottomrule
\end{tabular}
\caption{Paired correction outcomes.}
\label{tab:overlap}
\end{table}
\subsection{Modification counts}
\label{sec:comparison-cost}

On the 12,998 records corrected by both procedures, SSPICE changes
90,078 response cells and MILP changes 68,499. MILP therefore makes
23.96\% fewer changes on this subset. The respective means are 6.93
and 5.27 changes per record. Table~\ref{tab:common-cost} shows that the
smaller MILP median coexists with a larger maximum.
\begin{table}[htbp]
\centering\small
\begin{tabular}{lrr}
\toprule
Measure & SSPICE & MILP\\
\midrule
Common successful records & 12,998 & 12,998\\
Modified response cells & 90,078 & 68,499\\
Mean per record & 6.93 & 5.27\\
Minimum & 1 & 1\\
First quartile & 2 & 2\\
Median & 7 & 2\\
Third quartile & 9 & 5\\
Maximum & 31 & 50\\
\bottomrule
\end{tabular}
\caption{Modification costs on common successes.}
\label{tab:common-cost}
\end{table}
The paired results in Table~\ref{tab:paired-costs} distinguish the
aggregate advantage from record-specific outcomes. MILP changes fewer
fields in 5,412 records, costs tie in 6,783, and SSPICE changes fewer
in 803. Equal modification counts need not imply identical final
values. The 776 records corrected only by SSPICE account for its
remaining 11,865 modifications.
\begin{table}[htbp]
\centering\small
\begin{tabular}{lrrr}
\toprule
Paired outcome & Records & SSPICE cells & MILP cells\\
\midrule
Fewer changes with MILP & 5,412 & 51,005 & 21,708\\
Equal change counts & 6,783 & 25,385 & 25,385\\
Fewer changes with SSPICE & 803 & 13,688 & 21,406\\
\bottomrule
\end{tabular}
\caption{Paired modification costs.}
\label{tab:paired-costs}
\end{table}

\subsection{Imputation quality and recovery of pre-alteration values}
\label{sec:comparison-recovery}

Reference reconstruction is evaluated separately from admissibility
and intervention cost. It uses the same fixed 62-field projection
for both methods, denoted by $\mathcal R_{\rm ref}$. This projection
is used only to assess agreement with the reference; admissibility
checks and intervention costs retain all 71 original response fields.
Table~\ref{tab:reference-recovery} reports
reconstruction over the complete dataset. These measurements assess
agreement with the synthetic reference, not population accuracy.
\begin{table}[htbp]
\centering\small
\begin{tabular}{p{0.56\linewidth}rr}
\toprule
Measure on the reference projection & SSPICE & MILP\\
\midrule
Initially altered cells & 48,163 & 48,163\\
Altered cells restored to reference & 10,147 & 6,888\\
Restoration rate (\%) & 21.07 & 14.30\\
Changes to initially unaltered cells & 0 & 13,363\\
Final cells differing from reference & 38,016 & 54,638\\
Records identical to reference & 20,978 & 20,872\\
\bottomrule
\end{tabular}
\caption{Recovery relative to the reference.}
\label{tab:reference-recovery}
\end{table}
Final discrepancy equals initially altered cells not recovered plus
changes to initially unaltered cells: $48,163-10,147=38,016$ for
SSPICE and $48,163-6,888+13,363=54,638$ for MILP. These full-dataset
results include unresolved records; the paired analysis below uses
only common successes.
\par
Let $\mathcal B$ contain the 12,998 records resolved by both
procedures, $x^\star$ denote the pre-alteration reference, and
$\widehat{x}^{(m)}$ the output of method $m$. Define
\begin{equation}
\begin{aligned}
 \mathcal I_{\mathcal B}
 &=\{(i,j):i\in\mathcal B,\ j\in\mathcal R_{\rm ref},
                    \ x_{ij}^{(0)}\not\equiv x_{ij}^{\star}\},\\
 R_m&=\frac{1}{|\mathcal I_{\mathcal B}|}
       \sum_{(i,j)\in\mathcal I_{\mathcal B}}
       \mathbf{1}\{\widehat{x}_{ij}^{(m)}\equiv x_{ij}^{\star}\}.
\end{aligned}
\label{eq:paired-recovery}
\end{equation}
Among these 39,901 altered cells, SSPICE reconstructs 8,416 and MILP
6,888. Of them, 1,780 are recovered by both, 6,636 only by SSPICE,
5,108 only by MILP, and 26,377 by neither. The mean recovery rate
across affected variables, giving each variable equal weight, is
20.20\% and 15.80\%, respectively.
\par
All altered input cells are blank. A retained blank may become
structurally admissible after a routing change but does not restore
the reference value. To distinguish the frequency of filling from
agreement of selected values, let $\bot$ denote a blank and define
\begin{equation}
\begin{aligned}
 \mathcal F_{\mathcal B}
 &=\{(i,j)\in\mathcal I_{\mathcal B}:
       \widehat{x}_{ij}^{(S)}\ne\bot,
       \widehat{x}_{ij}^{(E)}\ne\bot\},\\
 Q_m&=\frac{1}{|\mathcal F_{\mathcal B}|}
       \sum_{(i,j)\in\mathcal F_{\mathcal B}}
       \mathbf{1}\{\widehat{x}_{ij}^{(m)}\equiv x_{ij}^{\star}\}.
\end{aligned}
\label{eq:common-filled-accuracy}
\end{equation}
Here $S$ denotes SSPICE and $E$ the MILP procedure.
Table~\ref{tab:paired-imputation} shows that SSPICE fills all altered
cells on this projection, whereas MILP fills 83.13\%. At the 33,169
locations filled by both, reference agreement is much closer: 21.56\%
and 20.77\%. The higher overall reconstruction rate is therefore
associated mainly with more frequent filling. This subset is selected
by the correction procedures and is not an independent sample for
estimating imputation accuracy.
\begin{table}[htbp]
\centering\small
\begin{tabular}{p{0.56\linewidth}rr}
\toprule
Quantity on common successful records & SSPICE & MILP\\
\midrule
Records & 12,998 & 12,998\\
Altered cells on the reference projection & 39,901 & 39,901\\
Altered cells receiving nonblank values & 39,901 & 33,169\\
Nonblank replacement rate (\%) & 100.00 & 83.13\\
Altered cells restored to reference & 8,416 & 6,888\\
Exact-recovery rate $R_m$ (\%) & 21.09 & 17.26\\
Mean variable-specific recovery (\%) & 20.20 & 15.80\\
Locations filled by both methods & 33,169 & 33,169\\
Correct values at jointly filled locations & 7,150 & 6,888\\
Exact agreement $Q_m$ (\%) & 21.56 & 20.77\\
\bottomrule
\end{tabular}
\caption{Paired reconstruction and imputation.}
\label{tab:paired-imputation}
\end{table}

\subsection{Computational phases}
\label{sec:comparison-time}

Table~\ref{tab:phase-times} separates correction from preparation and
verification. The SSPICE correction phase takes 5,119.64 seconds;
the MILP correction phase takes 14,504.82 seconds, or 2.83 times as
long in these executions. The corresponding total times are 5,427.30
and 15,132.20 seconds.
\begin{table}[htbp]
\centering\small
\begin{tabular}{lrr}
\toprule
Recorded phase & SSPICE & MILP\\
\midrule
Initial complete verification & 145.04 & 226.95\\
Translation into editrules & -- & 54.92\\
Agreement on initial records & -- & 14.70\\
Perturbed-configuration checks & -- & 9.53\\
Sparse MILP compilation & -- & 0.87\\
Worker model construction & -- & 1.86\\
Correction & 5,119.64 & 14,504.82\\
Final independent verification & 143.37 & 305.64\\
Complete procedure & 5,427.30 & 15,132.20\\
\bottomrule
\end{tabular}
\caption{Recorded elapsed times in seconds.}
\label{tab:phase-times}
\end{table}
The correction phases cover different algorithms and their internal
checks. Total times additionally include method-specific preparation
and other operations not itemized in the table; the complete-procedure
row must not be added to the preceding rows. Parallel task durations
are distinct from elapsed phase times. These measurements describe
one execution per procedure on the hardware specified in
Section~\ref{sec:computational-details}; they are not a repeated-run
benchmark or an end-to-end comparison with identical processing stages.

\subsection{A paired correction example}
\label{sec:comparison-example}

Record 2 illustrates the difference between admissibility,
intervention, and reconstruction. Its only injected change removes
\code{Q12}=1. Both procedures fill the missing response and satisfy
the final checks, but SSPICE restores 1 whereas MILP supplies 3.
Both corrections cost one; only the first reconstructs the reference.
The constraints admit several values and therefore cannot identify
the original response through minimum change alone.
\begin{table}[htbp]
\centering\small
\begin{tabular}{lrrr}
\toprule
 & Input & SSPICE & MILP\\
\midrule
Q12 & -- & 1 & 3\\
Modified response fields & -- & 1 & 1\\
\bottomrule
\end{tabular}
\caption{Two admissible one-cell repairs.}
\label{tab:paired-example}
\end{table}

\subsection{Final validation and implementation audit}
\label{sec:audit}

Table~\ref{tab:solver-status} relates the MILP termination states to
verified final admissibility. There are 11,640 feasible outputs with
status 0 and 1,358 with status 1. The 776 unresolved cases comprise
709 outputs with status 3 and 67 with status 5; no verified candidate
is retained for these cases. No timeout is recorded. Their unresolved
status therefore cannot be attributed collectively to expiration of
the nominal solver limit.
\begin{table}[htbp]
\centering\small
\begin{tabular}{rlrr}
\toprule
Status & Recorded outcome & Records & Admissible\\
\midrule
0 & Feasible, flagged optimal & 11,640 & 11,640\\
1 & Feasible, not flagged optimal & 1,358 & 1,358\\
3 & No verified candidate & 709 & 0\\
5 & No verified candidate & 67 & 0\\
\midrule
 & Total processed & 13,774 & 12,998\\
\bottomrule
\end{tabular}
\caption{MILP termination and final admissibility.}
\label{tab:solver-status}
\end{table}
Termination codes characterize the computation, rather than proving
that the corresponding editing problems have no admissible solution.
Indeed, SSPICE returns admissible corrections for all 776 cases.
The candidate audit identifies one verified contradiction to an
optimality flag. For record 3107, SSPICE changes five original
responses, whereas the MILP output changes six and is flagged optimal.
The complete SSPICE candidate satisfies both the editrules
representation and the new sparse MILP model, comprising 4,394 binary
variables and 5,445 constraints. Its response cost is evaluated under
the same unit-cost criterion. The check uses the saved constraints
without invoking the solver.
\par
This five-change admissible candidate disproves optimality of the
six-change output for that model and objective; it does not prove
that five is minimal. The audit does not identify the cause of the
incorrect flag, which may concern the solver or its integration.
The finding concerns this adapter and execution, rather than a
general limitation of MILP or editrules. It does not change the
independently verified admissibility and modification counts.

\section{Discussion and reproducibility}\label{sec:discussion}

\subsection{What the comparison establishes}

The shared specification permits separate assessment of correction
coverage, intervention cost, and reference reconstruction. SSPICE
restores admissibility over the entire correction population, whereas
the configured MILP procedure leaves some records unresolved. On
common successes, MILP has a lower aggregate modification cost;
reference reconstruction on the declared projection favors SSPICE.
Agreement at locations filled by both is closer than the overall
recovery rates, indicating the role of replacement frequency.
\par
The procedures use costs differently. SSPICE uses directional
penalties within stochastic search and prioritizes violation
reduction; MILP explicitly minimizes unit response cost under its
constraints. Their comparison therefore concerns two correction
strategies, rather than solvers optimizing an identical score.
Admissibility follows from checking final responses. Minimum-change
certification additionally requires excluding cheaper admissible
alternatives under the same domains, restrictions, and cost. The
record-specific counterexample shows why recorded optimality flags
must be distinguished from independently verified certificates.
\par
Minimum change does not guarantee recovery of unknown true responses
or preservation of distributions and subsequent estimates. SSPICE's
predecessor-conditioned proposals introduce empirical information
without guaranteeing all multivariate associations. Combining
contributions from different donors reduces dependence on one jointly
compatible donor, but does not retain an observed multivariate block
as a unit. The trade-off with joint hot-deck imputation requires
separate assessment; the present MILP adapter is a constraint-based
optimization procedure, not a joint hot-deck method.
\par
The empirical conclusions concern one synthetic questionnaire and one
configuration per procedure. Additional error mechanisms, donor
pools, seeds, and questionnaires would assess robustness. OR/XOR
grouping is illustrated in the tutorial but not used in FL525.
Applicability to statistical and administrative registers depends on
whether their requirements fit the supported representation.

\subsection{Replication layers}

The tutorial and Appendix~\ref{sec:use} describe package interfaces
independently of the full application. Reproducing the empirical
comparison additionally requires the common input, metadata,
correction controls, and final-response validation. Regenerating
comparison measures from completed outputs is distinct from repeating
the corrections. The audit recomputes validation and reference
measurements and tests the cheaper candidate in the same constraint
model; it does not rerun either correction procedure.

\subsection{Computational details}
\label{sec:computational-details}

The application uses \proglang{R} 4.4.3, SSPICE 0.1.0,
\pkg{editrules} 2.9.6, and \pkg{lpSolveAPI} 5.5.2.0-17.11 on Windows
11 x64. Both correction procedures use six workers. Computations were
performed on a laptop with an Intel Core i5-1145G7 processor at
2.60 GHz, four physical cores, eight logical threads, and 16 GB of RAM.
The software is available from CRAN at
\url{https://CRAN.R-project.org/package=SSPICE} and GitHub at
\url{https://github.com/pimassol/SSPICE}.

\subsection{Software development priorities}

A stable public interface for combined routing and logical-edit
preparation would reduce reliance on internal helpers. Independent
validation of original response outputs remains necessary when
canonical representations or local text codes are used. For the
MILP adapter, priorities include investigating the incorrect
optimality flag and termination states without verified candidates.
These are implementation checks, not extensions of SSPICE's formal
guarantees.

\section{Conclusions}\label{sec:summary}

SSPICE integrates metadata specification, graph construction,
preparation, diagnostics, and local stochastic correction for
structured statistical data. The tutorial explains its use; the FL525
application compares it with a joint editrules-based MILP procedure
under common requirements.
\par
SSPICE corrects every initially inadmissible record and has a shorter
recorded correction phase. MILP introduces fewer response changes in
aggregate on common successes. Reference reconstruction favors SSPICE
on the declared projection, primarily through more frequent filling;
agreement at jointly filled locations is closer. These findings
separate coverage, intervention, and reconstruction without claiming
universal superiority. A verified lower-cost candidate also refutes
one MILP optimality flag, emphasizing the role of independent
validation and candidate-level certification.

\appendix

\section[Using SSPICE]{Using \pkg{SSPICE}}\label{sec:use}

\subsection{Installation and entry points}
The implementation examined here is \pkg{SSPICE}~0.1.0, available from CRAN at \url{https://CRAN.R-project.org/package=SSPICE}, with source code and workflow scripts at \url{https://github.com/pimassol/SSPICE}. It is distributed under GPL version 3 or later and requires \proglang{R}~4.2.0 or later. Installation and help use the standard package mechanisms:
\begin{Code}
install.packages("SSPICE")
library("SSPICE")
help("build_DAG", package = "SSPICE")
help("correct_data", package = "SSPICE")
\end{Code}
The package supplies functions for graph construction, preparation, checking,
correction control, correction, and quality reporting. Table~\ref{tab:api}
collects the public entry points used to organize this workflow.
\begin{table}[t]
\centering\small
\begin{tabular}{p{0.42\textwidth}p{0.51\textwidth}}
\toprule
Function & Main role\\
\midrule
\code{build\_DAG()} & Convert routing metadata into a graph and structural diagnostics.\\
\code{prepare\_data()} & Prepare and align records, preserving intermediate representations.\\
\code{routing\_check()} & Check paths and, when requested, logical-edit variables.\\
\code{correction\_control()} & Set search costs, stopping rules, seed, and parallel execution.\\
\code{correct\_data()} & Construct candidate corrections and record-level diagnostics.\\
\code{correction\_quality\_report()} & Summarize corrections and available evaluation information.\\
\code{cached\_routing\_check()} & Reuse compatible checking artifacts under a manifest policy.\\
\bottomrule
\end{tabular}
\caption{Selected public interfaces in \pkg{SSPICE}~0.1.0. Internal helpers used
by the application adapter are distinguished from this public interface in the text.}
\label{tab:api}
\end{table}

\subsection{A small routing specification}
The following example makes the structural blank convention explicit. It uses
an identifier, the choice and detail questions, and an interview-end marker.
Routing metadata use columns \code{V1}, \code{V2}, and so on. The choice
category 1 jumps directly to \code{END}, skipping \code{DETAIL}.
\begin{Code}
routing <- read.table(text = paste(c(
  "ID;1;1;9999;0;0;.;.",
  "CHOICE;2;1;2;0;1;1;END",
  "DETAIL;1;0;100;0;0;.;.",
  "END;1;1;1;0;0;.;."
), collapse = "\n"), sep = ";", header = FALSE,
  na.strings = ".", stringsAsFactors = FALSE)
dag <- build_DAG(routing, analyze = FALSE)
x <- data.frame(ID = 1:4, CHOICE = c(1, 2, 1, 2),
                DETAIL = c(NA, 20, 20, NA), END = 1)
prepared <- prepare_data(x, dag)
\end{Code}
Here the first two records follow the intended paths; the last two illustrate
an undue response and a missing required response. These statements concern the
specified routing rather than the plausibility of the quantity 20.
The first six metadata fields are variable name, number of represented modes,
lower bound, upper bound, logical-group identifier, and routing count. Subsequent
fields contain category--target pairs for jumps. A routing count of zero means
ordinary continuation. A count of 98 denotes an unconditional jump. Positive
and negative group identifiers encode supported OR and XOR constructions;
these require the package's grouping conventions. The minimal example in this subsection and the
FL525 benchmark use no OR or XOR groups; the five-question example in
Section~\ref{sec:workflow} illustrates both constructions. This restriction matters when
interpreting the empirical coverage of the application.
\code{build\_DAG()} returns an object of class \code{sspice\_dag}. Its
components include the numerical routing table, variable names, transposed
incidence representation \code{Bt}, adjacency matrix \code{A}, and structural
diagnostics. Optional graph analysis can be disabled, as above, when only the
editing representation is needed. Cycles are rejected by default.
\code{prepare\_data()} returns a \code{sspice\_prepared\_data} object;
\code{prepared\$data} is the aligned representation used for checking.
Intermediate data are retained because grouping and presence coding need not
be reversible from the final numerical representation alone.

\subsection{Checking records and retaining identifiers}
Item mappings connect observed category codes to routing modes. Even where no
recoding is needed, the checking interface expects a mapping file. A header-only
mapping is sufficient for the example:
\begin{Code}
meta_dir <- tempfile("sspice_example_")
dir.create(meta_dir)
write.csv(data.frame(varname = character(), item_route = integer(),
                     item_dataset = integer()),
          file.path(meta_dir, "items_mapping.csv"), row.names = FALSE)
checked <- routing_check(prepared$data, dag$routes_numeric,
  dag$Bt, "ID", "items_mapping.csv", meta_dir)
checked$full_report
\end{Code}
The \code{full\_report} contains violation-level entries. Summaries by record
and by variable facilitate inspection, but their row counts should not be
confused with counts of distinct inconsistent records. A robust partition uses
unique identifiers from the full report:
\begin{Code}
bad_ids <- unique(checked$full_report$ID)
is_valid <- !prepared$data$ID %in% bad_ids
\end{Code}
For semantic edits, pass their names in \code{logical\_edit\_names}. This
enables an exhaustive scan of missing LEDIT values, including nodes not reached
during path traversal.

\subsection{Constructing candidate corrections}
A minimal correction call separates initially valid donors from records requiring
correction and fixes the interview-end marker:
\begin{Code}
control <- correction_control(seed = 20261201L,
                              use_parallel = FALSE)
repair <- correct_data(
  data = prepared$data[!is_valid, , drop = FALSE], dag = dag,
  record_id = "ID",
  donor_data = prepared$data[is_valid, , drop = FALSE],
  donor_data_validated = TRUE, immutable_variables = "END",
  items_mapping_file = file.path(meta_dir, "items_mapping.csv"),
  control = control)
repair$record_summary
\end{Code}
The assertion \code{donor\_data\_validated = TRUE} is appropriate only after
checking the donor records against the same specification. It avoids redundant
work; it does not validate the assertion on behalf of the caller. A small donor
pool may provide inadequate conditional support, and a finite search may leave
records unresolved. The interface returns those outcomes rather than treating
the existence of a call as evidence of success.
A production workflow also retains the original response columns. Text fields
may be represented internally by presence indicators, so exporting the
prepared numerical table would lose their codes. Original codes should be
preserved where unchanged, and any newly required codes need an explicit
replacement policy. The FL525 workflow follows this approach for two local-code
fields.

\subsection{Logical edits and the current adapter boundary}
The FL525 application reads five metadata files: routing, auxiliary definitions,
logical-edit definitions, item mapping, and a variable dictionary. The dictionary
identifies the original response fields and separates them from technical and
derived variables. VAUX and LEDIT definitions use nine-column tables; item
mapping uses named columns linking variables, routing modes, and dataset codes.
The application first builds the base DAG, prepares auxiliary variables, then
constructs and populates an extended DAG containing the logical-edit nodes.
In version 0.1.0 the distributed namespace does not export every helper needed
for this construction. The application adapter retrieves
\code{extend\_routing\_with\_logical\_edits} and
\code{create\_logical\_edit\_variables} using \code{getFromNamespace()}.
These are implementation details, despite their help entries. Reproducing this
adapter therefore requires the pinned package version. Consolidating semantic
metadata preparation behind a public entry point would make this part of the
workflow more stable. The distinction also prevents application-specific code
from being mistaken for a supported public package interface.

\section{Correction engine and implementation}\label{sec:implementation}

\subsection{Local proposals and donor distributions}
The correction engine works on records whose representation is already aligned
with the DAG. Reported violations determine a local set of candidate fields.
Proposals can fill a missing response, blank an undue response, flip a category,
or attempt a local logical-edit repair. Routing consequences are evaluated as
candidate states change. A local repair is therefore more than an independent
imputation of every missing field.
In the donor configuration used below, replacement modes are sampled from
conditional distributions estimated from the original valid donors. Conditioning
uses the active immediate predecessor and optional strata, with predecessor-only
and marginal fallbacks when required. Missing predecessor values are represented
in this process. The donor pool remains immutable: corrected records are not
added to it, and whole donor records are not simply copied onto inconsistent
records. This design keeps the replacement reference fixed during a run, while
allowing proposals to reflect some observed dependence structure.
Other supported replacement configurations include user-specified priors and
uniform sampling over domains. Their existence does not imply that all of them
were compared in the application. The finite proposal neighborhood, available
donor support, and stopping rules all affect the records the search can repair.

\subsection{Search score and acceptance}
The implementation combines routing, logical-edit, and auxiliary-consistency
counts with a change-distance term. Let $V_r(x)$, $V_l(x)$, and $V_a(x)$ denote
these internal violation counts. Its score has the form
\begin{equation}\label{eq:energy}
 E(x;x^{(0)})=w_r V_r(x)+w_l V_l(x)+w_a V_a(x)
                         +\lambda D(x,x^{(0)}).
\end{equation}
The implemented distance distinguishes the direction of a change:
\begin{equation}\label{eq:distance}
 D=p_f N_f+p_b N_b+p_c N_c,
\end{equation}
where $N_f$, $N_b$, and $N_c$ count fills, blanks, and changes between two
present values over the fields not excluded by the correction context. The
default penalties are $p_f=1$, $p_b=2$, and $p_c=3$, and $\lambda=2$.
All three violation weights default to 1. This internal objective is therefore
not the unit response-field count in Equation~\ref{eq:hamming}. In particular,
the benchmark does not compare two solvers optimizing an identical score.
It compares their ability to produce admissible records and evaluates their
exported changes with a common retrospective measure.
For a proposed state $y$, an additional transition term penalizes an increase
in the unweighted constraint count $V=V_r+V_l+V_a$:
\begin{equation}\label{eq:transition}
 E_t(y\mid x)=E(y;x^{(0)})+
             \eta\max\{0,V(y)-V(x)\},
\end{equation}
where $\eta=0.5$ by default. A decrease in $V$ is accepted directly. Otherwise
the simulated-annealing acceptance probability is
\begin{equation}\label{eq:accept}
 \min\left\{1,\exp\left[-\frac{E_t(y\mid x)-E(x;x^{(0)})}{T_t}\right]\right\}.
\end{equation}
The temperature decreases linearly to a positive terminal value during the
specified cooling fraction and then remains constant. The defaults use a
cooling fraction of 0.90 and a final temperature of $10^{-4}$. The search retains
a best state using violation count first and change distance second. It can
stop when the internal constraint count reaches zero; otherwise the iteration
budget limits the run. With an unspecified budget, the package uses the number
of DAG nodes.
These features define a practical metaheuristic rather than an exact
minimum-cost solver. Local proposals, direct acceptance of constraint
improvements, finite cooling, and early stopping preclude interpreting the run
as a proof of global optimality. Nor is the sequence used here a source of
stationary-distribution inference. The relevant output is a candidate record
accompanied by diagnostics and subsequent admissibility checks.

\subsection{Batching, caching, and result objects}
Independent records can be processed using a PSOCK cluster. The application
uses six workers and batches of 100 records. Shared setup constructs domains,
donor distributions, and checking artifacts before processing the batches;
these components need not be reconstructed for each record. Optional batch
checkpoints support recovery under compatible settings. The reported application
disables checkpoint resumption so that timing describes a new run.
The correction result retains corrected data, record summaries, unresolved
records, and checking information. Record summaries contain internal routing,
logical-edit, and auxiliary counts, a final score, and a resolved indicator.
These fields describe the correction engine's representation at termination.
As the application demonstrates, they should be audited against recomputed
checks rather than treated as the final source of truth in an export pipeline.

\subsection{An export and verification contract}
The application uses a stricter end-to-end contract. It exports only the original
response columns and technical fields, reads that CSV back, checks domains,
reconstructs auxiliary and logical-edit values, and checks the resulting records.
Record-level comparisons are joined by identifier, not by implicit row order.
Initially coherent donor records and immutable technical fields must remain
unchanged. This contract separates a search failure from an export or
representation failure and makes discrepancies inspectable.
Checksums of inputs and metadata, package versions, settings, phase timings,
and session information accompany the outputs. These artifacts make it
possible to establish which two runs can be compared without silently mixing
metadata revisions. They do not prove semantic equivalence of two independent
implementations on every possible record.


\end{document}